\documentclass[journal=jpccck,manuscript=article,compress,layout=onecolumn]{achemso}
\usepackage[utf8]{inputenc}
\usepackage{array}
\usepackage{wrapfig}
\usepackage{multirow}
\usepackage{tabularx}
\usepackage{soul}
\usepackage{pdfpages}

\author{Raphael Matozo Tromer}
\affiliation[University of Brasília]
{Institute of Physics, University of Brasília, Brasília, DF, 70910-900, Brazil}

\author{Jhionathan de Lima}
\affiliation[Federal University of Paraná]
{Department of Physics, Federal University of Paraná, UFPR, Curitiba, PR, 81531-980, Brazil}
\alsoaffiliation[CICTI]
{Interdisciplinary Center for Science, Technology, and Innovation (CICTI),  Federal University of Paraná,  UFPR, Curitiba, PR, 81530-000, Brazil}

\author{Carlos Maciel de Oliveira Bastos}
\affiliation[University of Brasília]
{Institute of Physics, University of Brasília, Brasília, DF, 70910-900, Brazil}

\author{Alexandre Cavalheiro Dias}
\affiliation[University of Brasília]
{Institute of Physics, University of Brasília, Brasília, DF, 70910-900, Brazil}

\author{Leander Michels}
\affiliation[University of Brasília]
{Institute of Physics, University of Brasília, Brasília, DF, 70910-900, Brazil}
\alsoaffiliation[SINTEF Industry]
{Department of Materials and Nanotechnology, SINTEF Industry, 7465 Trondheim, Norway}
\alsoaffiliation[Norwegian University of Science and Technology]
{Department of Physics, Norwegian University of Science and Technology (NTNU), 7491, Trondheim, Norway}

\author{Cristiano Francisco Woellner}
\affiliation[Federal University of Paraná]
{Department of Physics, Federal University of Paraná, UFPR, Curitiba, PR, 81531-980, Brazil}
\alsoaffiliation[CICTI]
{Interdisciplinary Center for Science, Technology, and Innovation (CICTI),  Federal University of Paraná,  UFPR, Curitiba, PR, 81530-000, Brazil}

\author{Luiz Ant\^onio Ribeiro Junior}
\email{luiz.a.ribeiro@ntnu.no}
\affiliation[Norwegian University of Science and Technology]
{Department of Physics, Norwegian University of Science and Technology (NTNU), 7491, Trondheim, Norway}
\alsoaffiliation[University of Brasília]
{Computational Materials Laboratory (LCCMat), Institute of Physics, University of Bras\'ilia, Bras\'ilia, Federal District 70910-900, Brazil}

\title{Configurational clustering before first principles labeling enables compact machine-learning interatomic potential datasets}
\usepackage{xcolor}

\usepackage{graphicx}
\usepackage{siunitx}   
\DeclareSIUnit\angstrom{\protect \text {Å}}
\DeclareSIUnit{\atom}{atom} 
\usepackage[version=4]{mhchem}  
\usepackage{breakurl}
\usepackage{float}
\usepackage{booktabs}
\usepackage[
    colorlinks=true,      
    linkcolor=magenta,       
    citecolor=magenta,       
    filecolor=black,       
    urlcolor=magenta,       
    pdfpagemode=UseNone  
]{hyperref}
\usepackage{multirow}

\begin{document}




\begin{abstract}
Constructing compact, representative datasets is a key challenge in developing machine-learning interatomic potentials (MLIPs), as their accuracy depends strongly on the configurational space sampled during training. Here, we introduce phonon-inspired $k$-means (PI-kmeans), a workflow for systematically reducing large configurational ensembles before expensive first-principles labeling. The method generates stochastic, phonon-like configurations through correlated perturbations of atomic positions and simulation-cell geometry, then identifies representative structures using $k$-means clustering. We then label the selected configurations with density functional theory and use them to train MLIPs. We assess this approach for graphene, hexagonal boron nitride, graphite, and diamond, covering different dimensionalities and bonding environments. Neuroevolution potential models trained on the resulting compact datasets reproduce reference structural, energetic, elastic, and vibrational properties, as well as finite-temperature behavior, and show transferability to carbon nanotubes. These results show that PI-kmeans can construct compact datasets that retain the configurational information needed for accurate MLIP development while reducing the number of configurations requiring expensive first-principles calculations.
\end{abstract}

\section*{Introduction}

Accurately modeling and characterizing realistic systems depends entirely on the capabilities of our available simulation techniques. While density functional theory (DFT) provides excellent predictive power~\cite{Jones2015density}, its high computational cost limits its application to hundreds of atoms and picosecond timescales~\cite{Kent2008computational, Goedecker1999linear}. Conversely, classical molecular dynamics (MD) simulations scale to much larger systems~\cite{Kadau2006molecular} but suffer from limited accuracy and transferability due to the rigid functional forms of traditional interatomic potentials~\cite{Mser2022interatomic, Leven2021recent}. To overcome this long-standing trade-off, machine-learning interatomic potentials (MLIPs) have emerged as a transformative tool in computational materials science, bridging the accuracy of first-principles methods with the computational efficiency necessary for large-scale atomistic simulations~\cite{Behler2016perspective, Butler2018machine, Deringer2019machine, Unke2021machine}.

Despite the success of MLIPs in accurately modeling and reproducing key physical properties across a wide variety of material systems~\cite{Song2024general, Hawthorne2025efficient, Mortazavi2020exploring, Byggmstar2021modeling}, their predictive accuracy and transferability remain critically dependent on the quality and representativeness of the training set~\cite{Kulichenko2024data, Li2025acritical}. The literature has extensively discussed the number of configurations required to construct a high-fidelity, transferable MLIP~\cite {Zhang2026constructing, Finkbeiner2024generating, Xu2023small, Gibson2025when}. In general, effective learning often demands large quantities of reference data. Ideally, however, the dataset should remain sufficiently compact to minimize computationally expensive DFT calculations while still being diverse enough to adequately sample the configurational space explored during atomistic simulations. Achieving this balance between compactness and configurational diversity remains a central challenge in developing reliable MLIPs~\cite{Zhang2025roadmap, Gibson2025when}.

Historically, the traditional strategy for generating MLIP training datasets usually relies on \textit{ab initio} molecular dynamics (AIMD) simulations performed under different thermodynamic conditions, typically combining multiple statistical ensembles such as NVT and NPT~\cite{Behler2007generalized, Kulichenko2024data, Bartk2010gaussian, Jacobs2025apratical}. We then label atomic configurations from these trajectories using first-principles calculations to obtain energies, forces, and virial tensors for model training. Although this procedure is straightforward and widely adopted, it presents important limitations. Because AIMD simulations are computationally expensive, trajectory lengths are generally limited to a few picoseconds, resulting in datasets of highly correlated configurations. Consecutive AIMD frames often differ only by small atomic displacements, resulting in substantial configurational redundancy and inefficient use of expensive first-principles calculations. Furthermore, generating such datasets often relies on manually designed workflows involving diverse simulation conditions, limiting automation, reproducibility, and scalability.

An alternative strategy for generating MLIP training datasets is to construct off-equilibrium configurations through stochastic atomic displacements applied directly to an equilibrium structure~\cite{Kulichenko2024data, Jacobs2025apratical}. In this approach, random perturbations are introduced into the atomic coordinates and lattice parameters to explore nearby regions of the potential-energy surface without computationally expensive AIMD simulations. Because the generated configurations are statistically independent, this methodology naturally avoids the strong temporal correlations commonly observed in short AIMD trajectories. In addition, random-displacement sampling enables straightforward generation of large configurational ensembles with controllable perturbation amplitudes, making it computationally attractive for rapid dataset construction.

Despite these advantages, purely stochastic sampling also presents important limitations. Large randomly generated ensembles often contain substantial configurational redundancy, since many distorted structures differ only weakly from one another. As a consequence, the resulting datasets may become dominated by highly similar configurations that contribute little additional information to the learning process. Furthermore, increasing the number of randomly generated structures to improve configurational diversity rapidly increases the number of candidate configurations requiring first-principles labeling, which may ultimately offset the computational advantages of stochastic sampling. Therefore, although random displacements efficiently explore local configurational variations around equilibrium structures, an additional strategy is needed to identify compact subsets of representative configurations while minimizing redundancy.

To further improve sampling efficiency and configurational diversity, active learning methodologies have emerged as one of the most widely adopted approaches for MLIP dataset generation~\cite{Smith2018less, Podryabinkin2017active, Zhang2019active}. In this framework, a preliminary model is iteratively trained and used to explore configurational space through MD simulations, while uncertainty metrics identify structures that require additional first-principles calculations~\cite{Peterson2017addressing, Imbalzano2021uncertainty, Chen2025neptrain}. While this adaptive procedure significantly improves dataset representativeness and reduces redundant configurations compared to conventional AIMD-based workflows, it requires multiple computationally expensive iteration loops to ensure convergency~\cite{Zhang2020dpgen}. In practice, AIMD simulations, random distortions, and active learning cycles are often combined to improve configurational coverage and enhance model transferability across different thermodynamic and structural conditions~\cite{Hawthorne2025efficient, Wang2026active}. Although these hybrid strategies are highly effective, they often lead to increasingly complex workflows involving large configurational pools and substantial first-principles labeling costs.

Consequently, developing efficient methodologies that reduce configurational redundancy while preserving structural diversity has become an important challenge in MLIP construction~\cite{Chang2024minimizing}. In this context, unsupervised clustering algorithms offer a promising, direct alternative for constructing compact, representative datasets~\cite{Glielmo2021unsupervised, Fonseca2021improving, Lebeda2024kmeans, Chen2024kmeans, Qi2024robust}. By identifying key structures within large candidate pools, this strategy minimizes redundancy by removing highly correlated configurations while preserving the structural diversity needed to accurately describe relevant regions of the potential energy surface~\cite{Ceriotti2019unsupervised}. Unlike active learning approaches, clustering-based dataset construction does not require uncertainty estimation, adaptive exploration, or iterative retraining procedures, resulting in a substantially simpler and computationally cheaper workflow~\cite{Fonseca2021improving}. Moreover, because configurational reduction occurs before first-principles labeling, the number of these expensive calculations can be drastically reduced before model training. The relatively low computational cost and straightforward implementation make this approach particularly attractive for resource-efficient generation and rapid development of robust MLIPs.

In this scenario, demand is increasing for user-friendly, automated configurational selection strategies that reduce the number of structures requiring first-principles labeling while preserving the essential diversity of atomic environments~\cite{Chang2024minimizing}. Such methodologies should efficiently identify the most representative configurations from large pregenerated datasets, eliminate redundant structures arising from highly similar local atomic arrangements, and improve the overall data efficiency of the training process~\cite{Lebeda2024kmeans, Chen2024kmeans}.

In this work, we introduce phonon-inspired $k$-means (PI-kmeans), a computational workflow for constructing compact, representative datasets for MLIP development. The approach generates large configurational ensembles through stochastic, phonon-like correlated perturbations of atomic positions and simulation-cell geometry, followed by $k$-means clustering~\cite{Lloyd1957least, Mcqueen1967some} to identify representative configurations before first-principles labeling. We evaluate the resulting datasets by training Neuroevolution Potential (NEP) models for graphene, hexagonal boron nitride ($h$-BN), graphite, and diamond, and assess their ability to reproduce structural, energetic, elastic, and vibrational properties, as well as finite-temperature behavior. We evaluate the transferability of the trained graphene model using armchair and zigzag carbon nanotubes (CNTs), which are not included in the training datasets. By showing that accurate, transferable potentials can be obtained from only a few hundred representative configurations, this work establishes PI-kmeans as a simple, computationally efficient strategy for reducing the first-principles labeling cost of MLIP dataset construction.

\section*{Results}

\subsection*{PIkmeans workflow}

\begin{figure}[h!]
\centering
\includegraphics[width=0.8\linewidth]{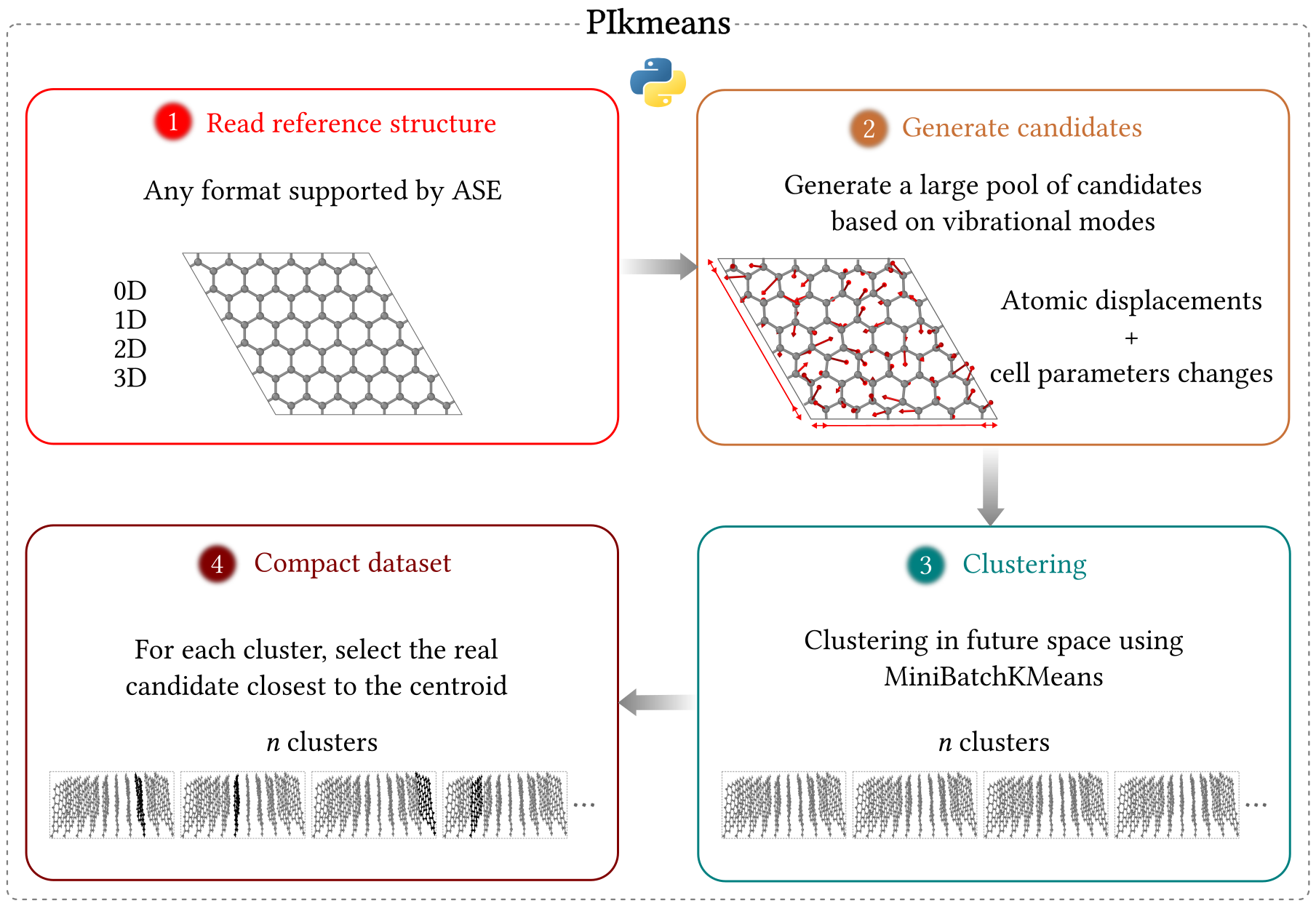}
\caption{Schematic workflow of the PIkmeans code.}
\label{fig:workflow}
\end{figure}

\autoref{fig:workflow} illustrates the workflow of the proposed phonon-inspired \textit{k}-means strategy for constructing compact and representative datasets for MLIPs, as implemented in the Python-based PIkmeans code. The workflow comprises four main steps. In step 1, the workflow reads a DFT-relaxed structure in any format supported by the Atomic Simulation Environment (ASE)~\cite{HjorthLarsen2017the} package, including its lattice vectors. In step 2, we generate a large configurational ensemble by applying stochastic phonon-like perturbations to both the atomic positions and lattice vectors. The atomic displacements are constructed as random superpositions of harmonic waves with randomly sampled wave vectors, polarizations, phases, and amplitudes, thereby generating correlated distortions representative of vibrational modes rather than independent random atomic displacements. Simultaneously, the lattice vectors are randomly perturbed within user-defined bounds to sample variations in the simulation-cell geometry. In step 3, the generated configurations are grouped into clusters using the \textit{k}-means algorithm. Finally, in step 4, we select one representative configuration from each cluster as the one closest to its centroid. The resulting compact dataset contains the selected representative structures, including their perturbed atomic positions and lattice vectors, which can then be labeled using DFT and used to train the desired MLIP.

\subsection*{Dataset representation and model accuracy}

\begin{figure}[h!]
\centering
\includegraphics[width=0.90\linewidth]{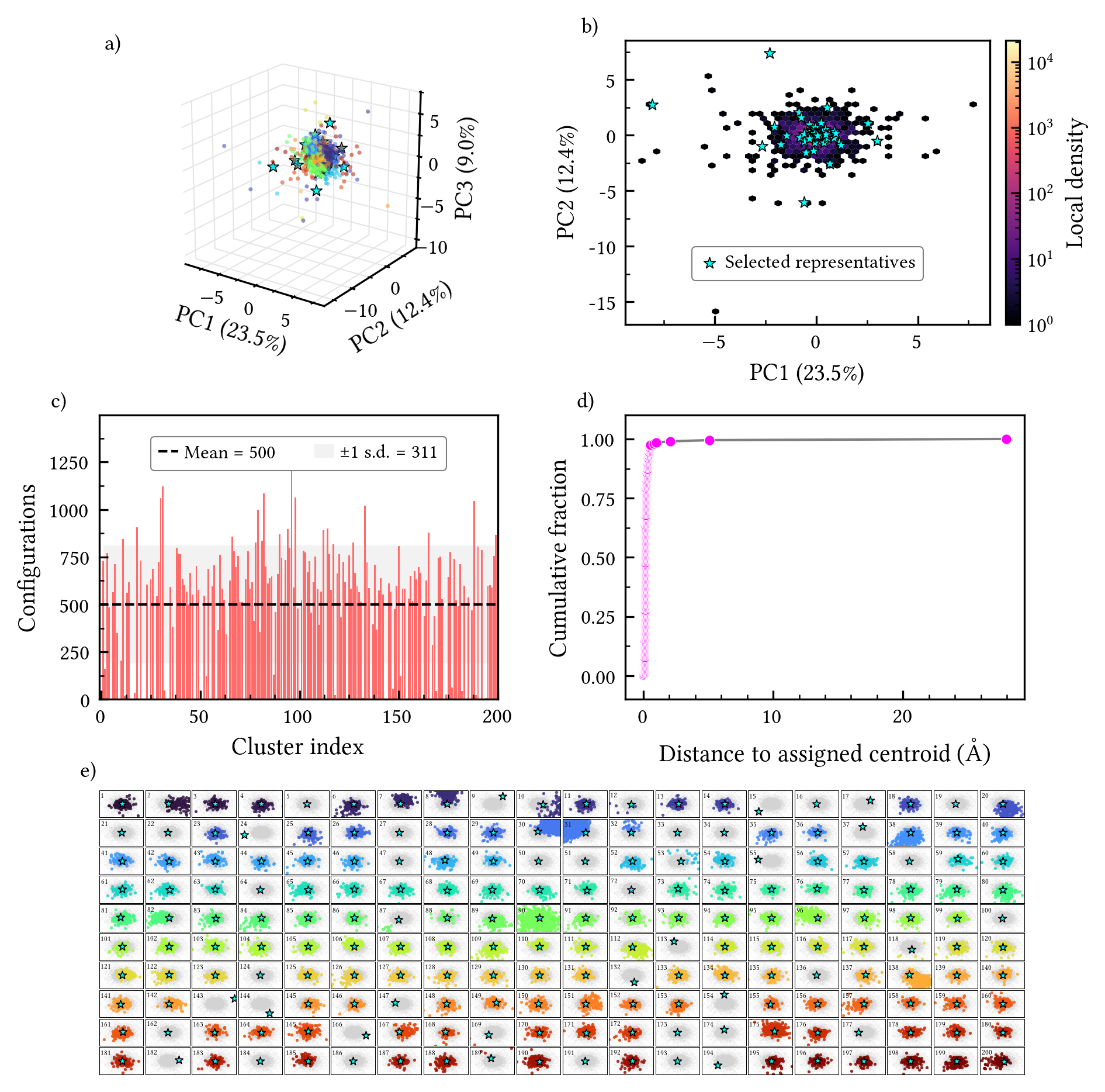}
    \caption{Configurational analysis of the graphene dataset generated by PIkmeans. (a) PCA projection of the \num{e5} candidate configurations, colored by cluster assignment. (b) Configurational density of the candidate ensemble and distribution of the selected representatives. (c) Population of the 200 clusters, with the mean cluster population and standard deviation indicated by the dashed line and shaded region, respectively. (d) Cumulative distribution of the distances between configurations and their assigned cluster centroids. (g) Individual PCA projections of the 200 clusters, with configurations colored according to cluster assignment and the selected representative configuration indicated by a cyan star.}
\label{fig:pikmeans_graphene}
\end{figure}

\autoref{fig:pikmeans_graphene} illustrates the configurational reduction achieved by PIkmeans for graphene, where \num{e5} candidate configurations were reduced to 200 representative structures, a 500-fold reduction that retains only 0.2\% of the original ensemble. The principal component analysis (PCA) projection in \autoref{fig:pikmeans_graphene}a shows that the generated configurations form a predominantly compact distribution around the equilibrium structure, with a broader population extending toward less densely sampled regions. The first three principal components account for 23.5\%, 12.4\%, and 9.0\% of the total variance, respectively, and therefore capture 44.9\% of the configurational variance.

Despite the strongly non-uniform population of the configurational space, the selected representatives are distributed throughout the region occupied by the candidate ensemble. As shown in \autoref{fig:pikmeans_graphene}b, most representatives are located within the high-density region, while additional configurations are selected from less populated peripheral regions. This behavior demonstrates that the clustering procedure does not simply favor the most frequently sampled configurations, but preserves distinct regions of the configurational space. The cluster populations shown in \autoref{fig:pikmeans_graphene}c further highlight this non-uniformity, with an average population of 500 configurations per cluster and a standard deviation of approximately 311 configurations. Nevertheless, each of the 200 clusters contributes exactly one configuration to the final dataset, preventing highly populated regions from dominating the selected training set.

The distribution of distances between configurations and their assigned cluster centroids in \autoref{fig:pikmeans_graphene}d shows that most configurations lie close to their corresponding centroids, indicating well-defined local clusters. Because we select the configuration closest to each centroid as the representative, the resulting dataset provides a representative sample of the configurations within each cluster. The individual PCA projections of the clusters in \autoref{fig:pikmeans_graphene}e provide a more detailed view of this selection process. Each panel corresponds to one of the 200 clusters and shows its selected representative, demonstrating that the final dataset contains one representative from each partition of the configurational ensemble. This ensures that low-population regions, which random sampling can underrepresent, are explicitly retained in the training dataset. Overall, these results suggest that combining phonon-like displacement generation and clustering provides a compact dataset that retains configurational diversity while avoiding unnecessary duplication of closely related structures. This is particularly relevant for MLIP development, where the computational cost of generating reference energies and forces can otherwise limit dataset construction.

\begin{figure}[h!]
\centering
\includegraphics[width=0.8\linewidth]{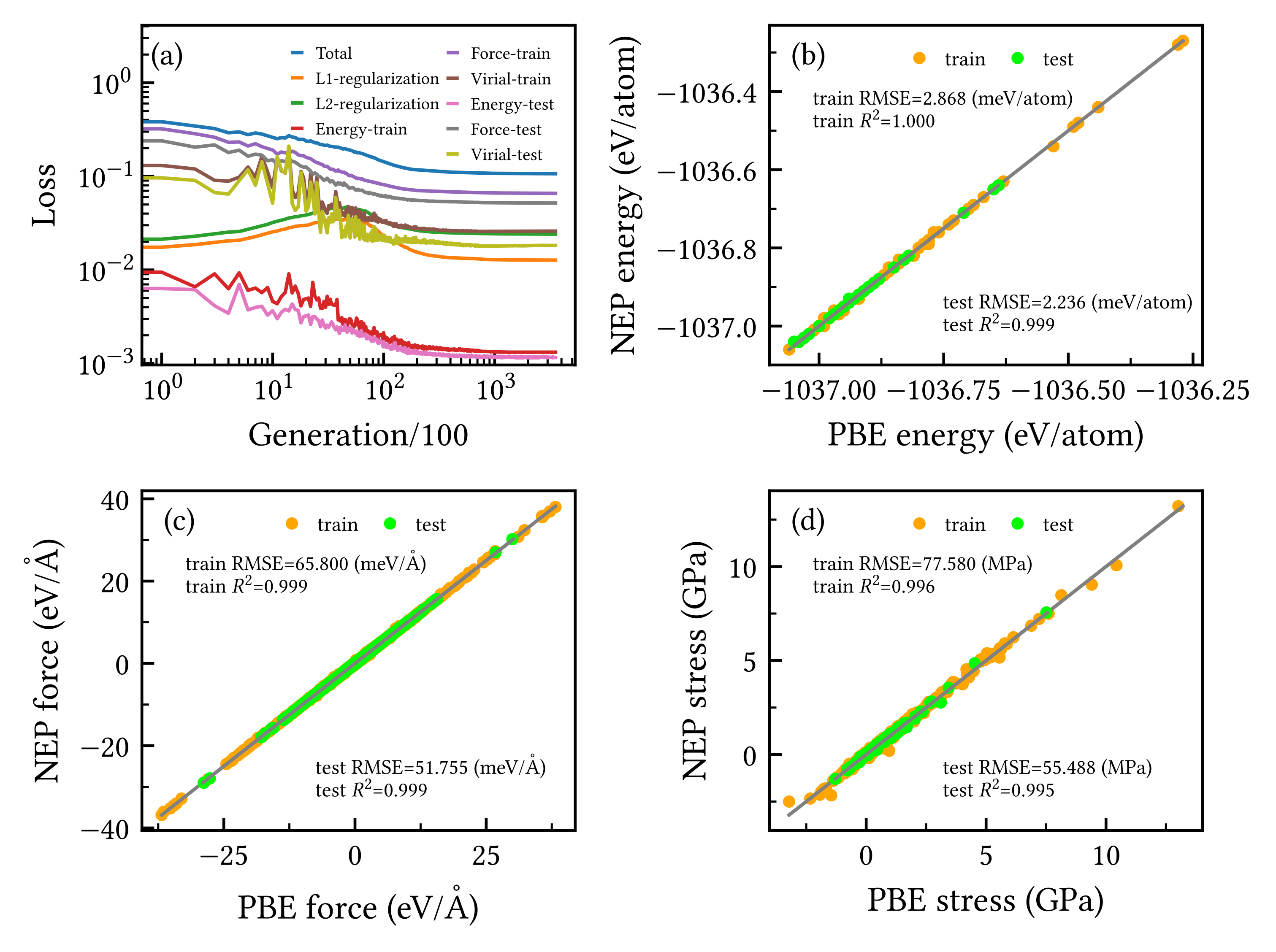}
    \caption{Training efficiency and accuracy of the NEP model for graphene. (a) Evolution of the individual components of the loss function for the training and test sets as a function of generation. Comparison of (b) energy, (c) force, and (d) stress predicted by the NEP model with the DFT reference data for both training and test sets.}
\label{fig:nep_result_graphene}
\end{figure}

\autoref{fig:nep_result_graphene} shows the training convergence and predictive performance of the NEP model for graphene as a representative case. The corresponding results for the other materials are provided in the \href{https://pubs.acs.org/doi/suppl/}{Supporting Information}. The total loss and its components associated with energy, forces, and virial in \autoref{fig:nep_result_graphene}a show a consistent decreasing trend for both the training and test sets as the number of generations increases. Convergence is reached after approximately \num{e5} generations, well before the maximum number of generations used for training, indicating that the optimization of the potential parameters was effectively completed.

The parity plots comparing the NEP predictions with the DFT reference data are shown for the energy (\autoref{fig:nep_result_graphene}b), atomic forces (\autoref{fig:nep_result_graphene}c), and stress tensor (\autoref{fig:nep_result_graphene}d). The NEP model's high predictive accuracy is shown by coefficients of determination ($R^2$) exceeding 0.99 for all three quantities. The corresponding root-mean-square errors (RMSEs) are below \qty{3}{\milli\electronvolt\per\atom} for the energy, \qty{69}{\milli\electronvolt\per\angstrom} for the forces, and \qty{78}{\MPa} for the stress. The close overlap between the training and test predictions further indicates that the model does not exhibit significant overfitting and that the compact dataset provides sufficient configurational diversity for learning the relevant energy, force, and virial relationships.

\subsection*{Structural, energetic, and elastic properties}

\autoref{tab:2d_properties} compares the equilibrium lattice parameter, elastic constants, Young's modulus, and Poisson's ratio obtained from the NEP models with the corresponding DFT results. We also include experimental values where available. For graphene, the NEP model reproduces the PBE equilibrium lattice parameter exactly, with both methods yielding $a=\qty{2.47}{\angstrom}$, corresponding to a deviation of only 0.4\% from experiment. The elastic properties are also well reproduced, with deviations of 3.3\%, 22.1\%, and 0.7\% for $C_{11}$, $C_{12}$, and $C_{66}$, respectively. The resulting Young's modulus differs by only 2.0\% from the PBE value, while the Poisson's ratio shows a somewhat larger deviation of 16.7\%. Both quantities remain close to the corresponding experimental values. 

A similar level of agreement is observed for $h$-BN. The equilibrium lattice parameter is reproduced exactly with respect to PBE and differs by only 0.4\% from experiment. The elastic constants show deviations of 2.3\%, 13.5\%, and 1.0\% for $C_{11}$, $C_{12}$, and $C_{66}$, respectively. For graphene, $C_{12}$ shows the largest discrepancy, whereas the shear modulus $C_{66}$ is reproduced particularly well. The Young's modulus differs by only 1.0\% from PBE, while the Poisson's ratio deviates by approximately 13.6\%. The NEP Young's modulus and Poisson's ratio remain within reasonable agreement with the available experimental data.

Overall, the NEP models reproduce the PBE equilibrium and elastic properties of graphene and $h$-BN with small deviations for both systems. The largest discrepancies occur consistently for $C_{12}$, which involves the coupled response of the two in-plane directions and is therefore more sensitive to the configurational sampling of the training set. This is consistent with the limited representation of shear and coupled-strain configurations in the compact datasets. Importantly, the overall agreement is obtained despite the substantial reduction of the configurational space prior to DFT labeling, demonstrating that the PIkmeans-selected configurations retain the local environments required to describe key ground-state properties.

\begin{table}[h!]
    \centering
    \caption{Equilibrium lattice parameter ($a$), elastic constants ($C_{ij}$), Young's modulus ($Y$), and Poisson's ratio ($\nu$) of graphene and $h$-BN obtained using NEP and PBE. Experimental values are included where available.}
    \resizebox{0.8\linewidth}{!}{
    \begin{tabular}{cccccccc}
        \toprule
        \multirow{2}{*}{Structure} & \multirow{2}{*}{Method} & $a$  & $C_{11}$ & $C_{12}$ & $C_{66}$ & $Y$ & $\nu$ \\
         &  & (\unit{\angstrom}) & (\unit{\newton\per\meter}) & (\unit{\newton\per\meter}) & (\unit{\newton\per\meter}) & (\unit{\newton\per\meter}) \\
        \midrule
        \multirow{3}{*}{graphene} & NEP           & 2.47       & 365.03      & 76.40         & 144.32  & 349.04                     & 0.21 \\
                                  & PBE           & 2.47       & 353.26      & 62.59         & 145.33  & 342.17                     & 0.18 \\
                                  & experiment    & 2.46$^{a}$ & --          & --            & --      &  340$^{b}$, 342$^{c}$      & 0.19$^{c}$ \\
        \midrule
        \multirow{3}{*}{$h$-BN} & NEP             & 2.51       & 296.48       & 73.61        & 111.44  &  278.20                     & 0.25 \\
                                & PBE             & 2.51       & 289.90       & 64.88        & 112.51  &  275.38                     & 0.22 \\
                                & experiment      & 2.50$^{d}$ & 270.01$^{e}$ & 56.28$^{e}$  &  --     &  259.89$^{e}$, 289.78$^{f}$  & 0.21$^{g}$\\
        \bottomrule
    \multicolumn{8}{l}{\footnotesize $^{a}$Ref.~\cite{Baskin1955lattice}. $^{b}$Ref.~\cite{Lee2008measurement}. $^{c}$Ref.~\cite{Politano2015probing}.}\\
    \multicolumn{8}{l}{\footnotesize $^{d}$Ref.~\cite{Lynch1966effect}. $^{e}$Values reported in \unit{\GPa} in Ref.~\cite{Bosak2006elasticity} converted to \unit{\N/m} using an effective thickness of \qty{3.33}{\angstrom}.}\\
    \multicolumn{8}{l}{\footnotesize $^{f}$Ref.~\cite{Falin2017mechanical}. $^{g}$Calculated as $C_{12}/C_{11}$ using the elastic constants reported in Ref.~\cite{Bosak2006elasticity}.}
    \end{tabular}}
    \label{tab:2d_properties}
\end{table}

For the three-dimensional (3D) systems, we compare the structural and elastic properties obtained with the NEP models with the corresponding DFT and experimental results, as summarized in \autoref{tab:3d_properties}. For diamond, we converted the primitive-cell lattice parameter to the conventional-cell representation as $a_{\mathrm{conv}}=a_{\mathrm{prim}}\sqrt{2}$ to enable direct comparison with experimental values reported for the conventional cubic cell. For graphite, the NEP model reproduces the PBE equilibrium lattice parameters exactly for both $a$ and $c$. The in-plane lattice parameter $a$ also agrees exactly with the experimental value, while the predicted $c$ differs from experiment by only 0.3\%. The in-plane elastic properties show mixed agreement. The deviations from PBE are 12.7\% for $C_{11}$ and only 1.4\% for $C_{66}$, whereas $C_{12}$ shows a substantially larger deviation of 62.8\%. This behavior is consistent with the limited representation of coupled and shear deformations in the compact training dataset. The out-of-plane elastic properties exhibit considerably larger deviations. The NEP prediction of $C_{33}$ differs from PBE by approximately 290\%, while $C_{13}$ deviates by approximately 264\%. These large relative deviations should be interpreted with caution because both quantities reflect the weak interlayer response and have relatively small PBE reference values. Notably, both the present NEP and PBE calculations predict a negative $C_{13}$ for graphite. Previous PBE and MLIP calculations have also reported a negative value~\cite {Shaidu2021asystematic}, whereas experimental measurements report values of 0 and \qty{15}{\GPa}. Thus, the negative $C_{13}$ predicted by the present NEP is not an artifact specific to the trained model, but is already present in the underlying PBE reference. This behavior highlights $C_{13} $'s sensitivity to the description of intralayer-interlayer coupling. For $C_{44}$, the NEP predicts a small negative value, in contrast to the positive PBE and experimental values. Although this result indicates a discrepancy with the reference data, other MLIPs have also reported negative $C_{44}$ values for graphite~\cite {Shaidu2021asystematic}, suggesting that this delicate elastic response can be challenging to reproduce accurately. The sensitivity of $C_{13}$ and $C_{44}$ is consistent with their dependence on the weak interlayer interactions, as both constants couple the strong in-plane response to the out-of-plane degrees of freedom.

For diamond, the NEP model reproduces the PBE lattice parameter with a deviation of only 0.3\% and remains within 0.3\% of the experimental value. The NEP model similarly reproduces diamond's elastic properties well. The NEP predictions deviate from PBE by 5.7\% for $C_{11}$ and 1.1\% for $C_{44}$, indicating that the compact dataset captures the local curvature of the potential-energy surface around equilibrium with good accuracy. The NEP value of $C_{11}$ also agrees closely with experiment. The larger discrepancy observed for $C_{12}$ relative to experiment should be interpreted in relation to the PBE reference. The NEP value is 30.2\% lower than the PBE result, while the PBE value is already $\sim 25\%$ lower than the experimental values. Thus, although the NEP introduces an additional deviation from the PBE reference, part of the discrepancy with experiment is already present at the PBE level, since the NEP is trained to reproduce the DFT potential-energy surface rather than experimental properties.

\begin{table}[h!]
    \centering
    \caption{Equilibrium lattice parameters ($a$, $c$) and elastic constants ($C_{ij}$) of graphite and diamond obtained using NEP and PBE. Experimental values are included where available.}
    \resizebox{0.90\linewidth}{!}{
    \begin{tabular}{cccccccccc}
        \toprule
        \multirow{2}{*}{Structure} & \multirow{2}{*}{Method} & $a$ & $c$  & $C_{11}$ & $C_{12}$ & $C_{13}$ & $C_{33}$ & $C_{44}$ & $C_{66}$ \\
         &  & (\unit{\angstrom}) & (\unit{\angstrom}) & (\unit{\GPa}) & (\unit{\GPa}) & (\unit{\GPa}) & (\unit{\GPa}) & (\unit{\GPa}) & (\unit{\GPa})\\
        \midrule
        \multirow{3}{*}{graphite} & NEP           & 2.46       & 6.69       & 1199.41     & 320.55     & -26.90  & 251.85      & -21.04     & 439.43                           \\
                                  & PBE           & 2.46       & 6.69       & 1064.00     & 196.96     & -7.40   & 64.66       & 2.50       & 433.52 \\
                                  & experiment    & 2.46$^{a}$ & 6.71$^{a}$ & 1109$^{a}$, 1060$^{b}$  & 139$^{a}$, 180$^{b}$  & 0$^{a}$, 15$^{b}$ & 38.7$^{a}$, 37$^{b}$  & 5.0$^{a}$, 0.27$^{b}$  & 485$^{a}$  \\
        \midrule
        \multirow{3}{*}{diamond} & NEP           & 3.58       & -- & 1080.33                & 64.37                & -- & -- & 490.47 & --\\
                                 & PBE           & 3.57       & -- & 1146.10                & 92.15                & -- & -- & 495.77 & --\\
                                 & experiment    & 3.57$^{c}$ & -- & 1080$^{c}$, 1079$^{d}$ & 127$^{c}$, 124$^{d}$ & -- & -- & 576$^{c}$, 578$^{d}$ & -- \\
        \bottomrule
    \multicolumn{10}{l}{\footnotesize $^{a}$Ref.~\cite{Bosak2007elasticity}. $^{b}$Ref.~\cite{Seldin1970elastic}.  $^{c}$Ref.~\cite{Zouboulis1998temperature}. $^{d}$Ref.~\cite{McSkimin1972elastic}} \\
    \multicolumn{10}{l}{\footnotesize $^{*}$For diamond, the calculated lattice parameter was converted from the primitive to the conventional cell as $a_{\mathrm{conv}}=a_{\mathrm{prim}}\sqrt{2}$.}\\
    \end{tabular}}
    \label{tab:3d_properties}
\end{table}

\begin{figure}[h!]
\centering
\includegraphics[width=0.8\linewidth]{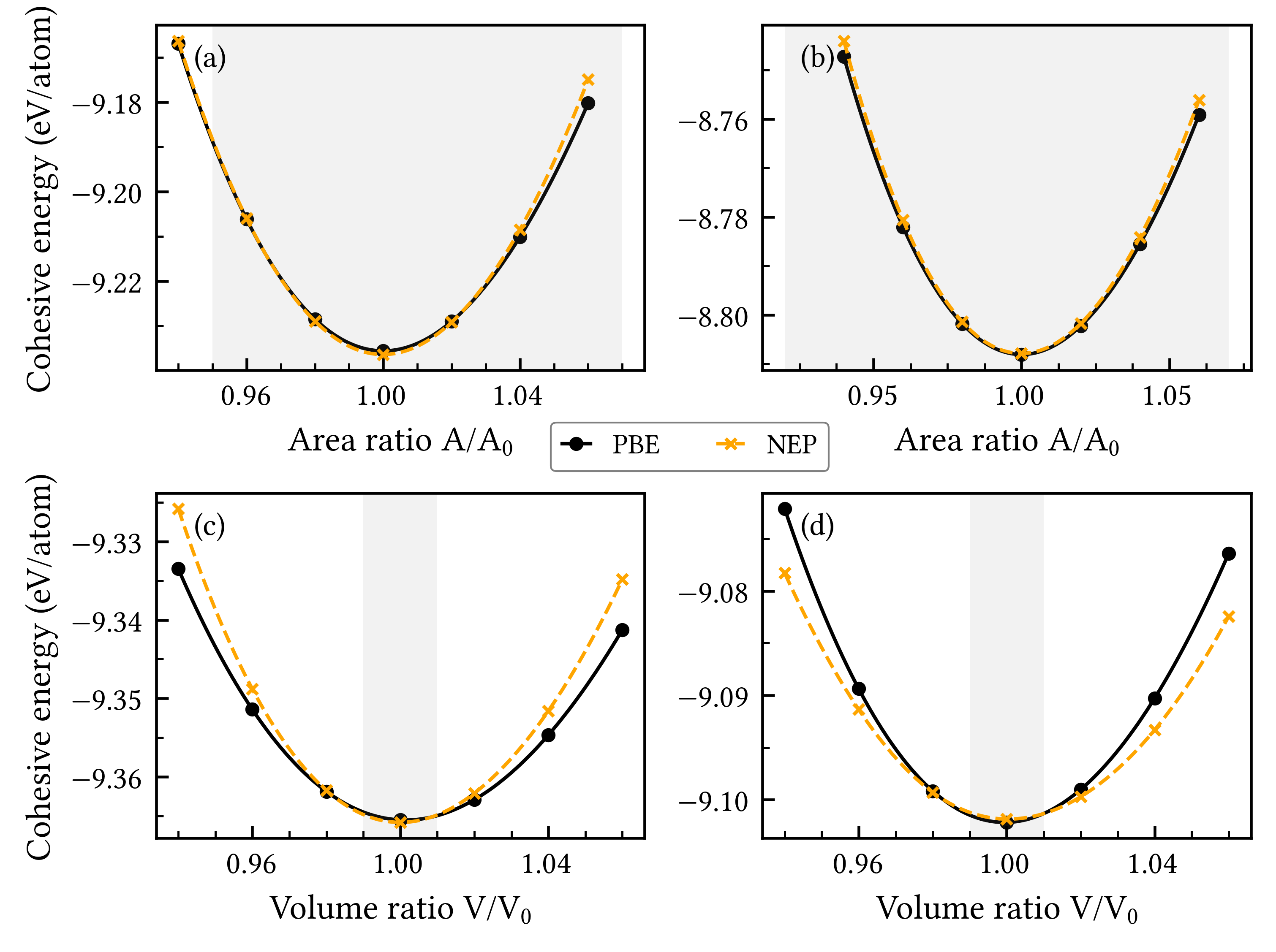}
    \caption{Comparison of the cohesive energy as a function of the normalized unit-cell area $(A/A_0)$ or volume $(V/V_0)$ for (a) graphene, (b) $h$-BN, (c) graphite, and (d) diamond, obtained by isotropically expanding and contracting the lattice vectors using NEP and PBE. Here, $A_0$ and $V_0$ denote the equilibrium area and volume, respectively. The shaded regions indicate the ranges of normalized area or volume represented in the corresponding training datasets.}
    \label{fig:energyxstrain}
\end{figure}

\autoref{fig:energyxstrain} illustrates the variation in cohesive energy of (a) graphene, (b) $h$-BN, (c) graphite, and (d) diamond under isotropic expansion and contraction. For the planar structures, we varied only the in-plane lattice vectors, so the cohesive energy is expressed as a function of the normalized area $(A/A_0)$. For the 3D systems, we simultaneously expanded or contracted all lattice vectors, and we express the energy as a function of the normalized volume $(V/V_0)$. For all systems, the NEP results closely follow the trends obtained with PBE within the configurational range sampled during training. In particular, for graphene and $h$-BN, the NEP curves remain in excellent agreement with PBE over the entire investigated range, from $-6\%$ to $+6\%$. This behavior is consistent with the broad configurational coverage of the corresponding training datasets, which include normalized areas ranging from $A/A_0=0.95$ to $1.07$ for graphene and from $0.92$ to $1.07$ for $h$-BN, as indicated by the shaded regions. Consequently, most configurations probed in the energy-scaling calculations fall within the range covered during training. For graphite and diamond, in contrast, the training datasets contain configurations within a much narrower range of normalized volumes, from $V/V_0=0.99$ to $1.01$. Accordingly, the NEP curves closely reproduce the PBE results near the equilibrium configuration but progressively deviate from the reference calculations outside this interval. This behavior highlights the direct relationship between the configurational coverage of the compact datasets and the range over which the resulting NEP models accurately reproduce the underlying potential-energy surface. The observed deviations for the 3D systems also reflect the choice of the maximum displacement used during dataset generation $(\delta=\qty{0.2}{\angstrom})$, which may provide insufficient configurational coverage for these systems. A larger maximum displacement could therefore be more appropriate for graphite and diamond. Importantly, both methods consistently reproduce the well-defined minima at $A/A_0=1$ for the two-dimensional (2D) systems and $V/V_0=1$ for the 3D systems, confirming that the equilibrium configurations are correctly described.

\subsection*{Finite-temperature stability}

\begin{figure}[h!]
\centering
\includegraphics[width=0.8\linewidth]{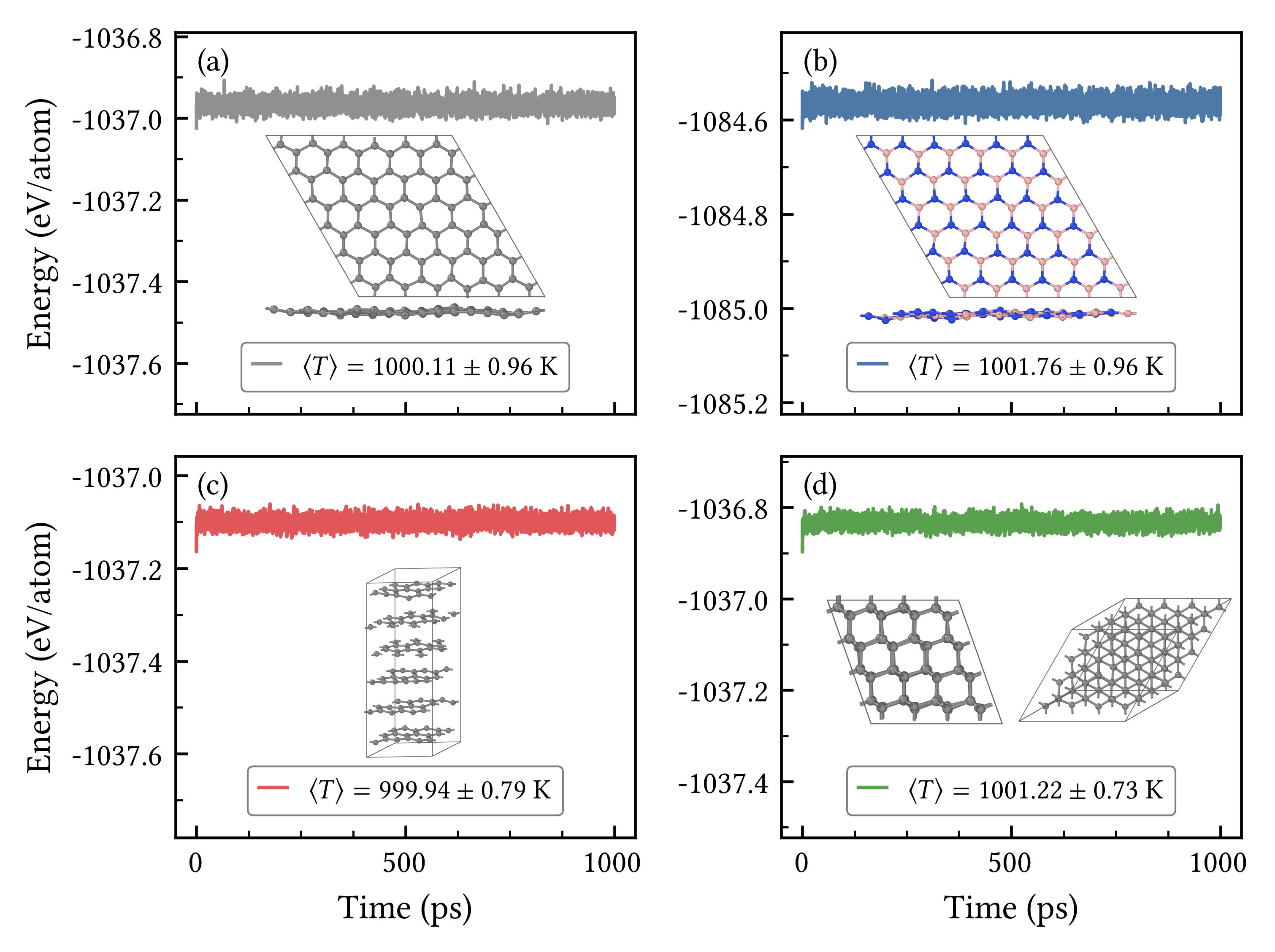}
    \caption{Energy fluctuations of (a) graphene, (b) $h$-BN, (c) graphite, and (d) diamond during NVT simulations at \qty{1000}{\kelvin}. The insets show snapshots of each structure at the final simulation step.}
\label{fig:nvt}
\end{figure}

\autoref{fig:nvt} displays the energy profiles of (a) graphene, (b) $h$-BN, (c) graphite, and (d) diamond during NVT simulations at \qty{1000}{\kelvin} using the respective NEP models. In all cases, the total energy fluctuates around a stable mean value, indicating that the systems reach thermal equilibrium without undergoing structural degradation. The insets confirm that all structures preserve their geometric integrity throughout the simulations. In particular, graphene and $h$-BN remain planar, while graphite retains its layered structure. The average interlayer distance in graphite is approximately \qty{3.35}{\angstrom}, consistent with its ground-state equilibrium value~\cite{Bosak2007elasticity}.

\subsection*{Vibrational properties and transferability}

\begin{figure}[h!]
\centering
\includegraphics[width=0.8\linewidth]{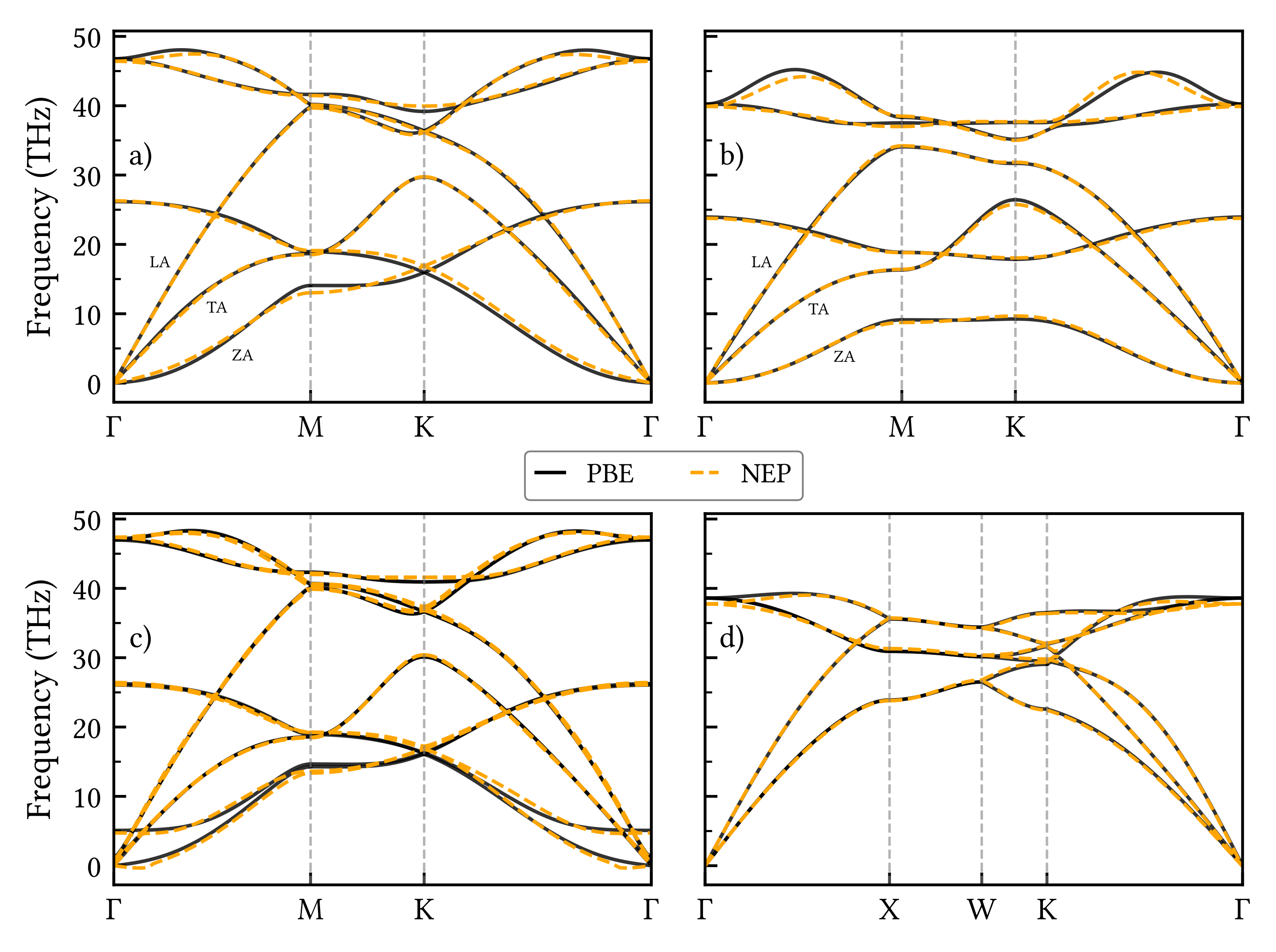}
\caption{Comparison of the phonon dispersions of (a) graphene, (b) $h$-BN, (c) graphite, and (d) diamond, obtained with NEP and PBE. The labels LA, TA, and ZA denote the longitudinal, transverse, and flexural acoustic phonon modes, respectively.}
\label{fig:phonons}
\end{figure}

\autoref{fig:phonons} presents the phonon dispersions of (a) graphene, (b) $h$-BN, (c) graphite, and (d) diamond, obtained using the respective NEP models, compared with the corresponding DFT reference data. For all structures, the NEP models closely reproduce the trends obtained with PBE. For the 2D systems, the three acoustic phonon branches are correctly recovered, including the characteristic linear dispersion of the in-plane modes (longitudinal (LA) and transverse (TA)), and the quadratic dispersion of the out-of-plane mode (flexural (ZA)) near the $\Gamma$-point. Only minor deviations are observed for the high-frequency optical modes. Similarly good agreement is obtained for 3D systems, including graphite, whose description is particularly challenging because weak interlayer van der Waals (vdW) interactions give rise to low-frequency interlayer modes. Overall, the close agreement with PBE shows that the NEP models accurately capture vibrational properties in both 2D and 3D structures.

\begin{figure}[h!]
\centering
\includegraphics[width=1.0\linewidth]{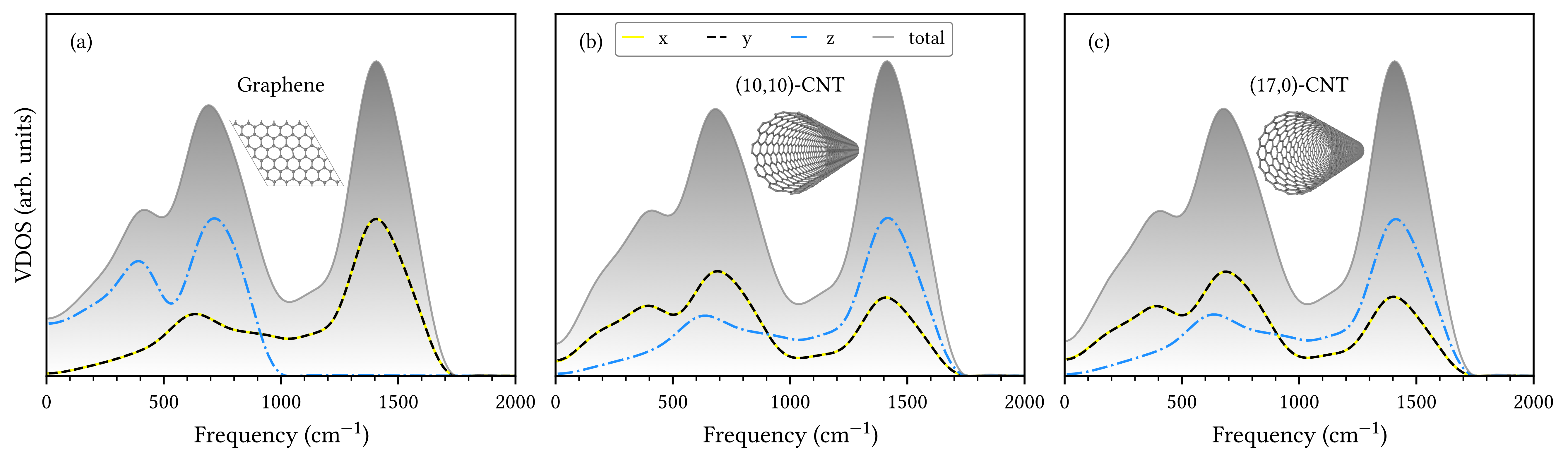}
    \caption{Directional vibrational density of states (VDOS) of (a) graphene, (b) $(10,10)$-, and (c) $(17,0)$-carbon nanotubes, projected onto the $x$, $y$, and $z$ Cartesian directions. The CNTs are aligned along the $z$-axis, while the graphene sheet lies in the $xy$-plane. The insets show the representations of the graphene sheet and carbon nanotube models.}
\label{fig:vdos}
\end{figure}

To evaluate the transferability of the graphene NEP model to other $\mathrm{sp^2}$ carbon structures, the directional vibrational density of states (VDOS) in Cartesian coordinates was calculated for the $(10,10)$- and $(17,0)$-CNTs, together with the graphene sheet at room temperature, as shown in \autoref{fig:vdos}. For graphene, the in-plane isotropy is clearly evidenced by the degeneracy of the $x$ and $y$ components. A prominent peak appears near \qty{1400}{\centi\meter^{-1}}, corresponding to the G band commonly observed in graphene Raman spectra~\cite {Ferrari2006raman}. In contrast, the out-of-plane flexural modes, projected along the $z$ direction, are confined to lower frequencies, extending to approximately \qty{1000}{\centi\meter^{-1}}, consistent with the expected vibrational behavior of graphene~\cite{Lindsay2010flexural}. For the CNTs, the degeneracy of the $x$ and $y$ components reflects their transverse isotropy when aligned along the $z$ axis. Compared with the planar structure, the CNT spectra show more pronounced low-frequency features, which arise from additional low-energy vibrational modes associated with nanotube curvature~\cite {SnchezPortal1999ab}. The axial spectra, by contrast, closely resemble the in-plane components of graphene, reflecting the common $\mathrm{sp^2}$ covalent bonding environment~\cite{SnchezPortal1999ab}. Since the two CNTs have similar radii, their directional VDOS profiles are also very similar. Moreover, the total VDOS is remarkably similar among the two CNTs and graphene, indicating that the dominant vibrational features are largely preserved upon transforming the planar $\mathrm{sp^2}$ network into a curved geometry.

\section*{Discussion}

The results demonstrate that PIkmeans can substantially reduce the number of configurations requiring first-principles labeling while retaining sufficient configurational information for accurate MLIP development. Across graphene, $h$-BN, graphite, and diamond, the compact datasets enabled NEP models to reproduce equilibrium structural properties, cohesive-energy trends, elastic response, and phonon dispersions with good agreement with the corresponding PBE calculations. Agreement in vibrational properties is particularly relevant because phonon frequencies probe the curvature of the potential-energy surface around equilibrium and therefore provide a more stringent assessment than energy and force errors alone.

An important aspect of the results is the relationship between configurational coverage and model accuracy. For graphene and $h$-BN, the selected datasets span relatively broad ranges of lattice perturbations, and the corresponding NEP models reproduce the PBE energy--area curves over the investigated range. In contrast, graphite and diamond were sampled within narrower volume ranges, and deviations become more pronounced outside these intervals. Although all systems used the same maximum atomic displacement of $\delta=\qty{0.20}{\angstrom}$, the resulting configurational coverage was not equivalent in relative strain because cell perturbations depend on the generated displacement fields and the characteristic dimensions and geometry of each structure. Consequently, the 2D systems sampled broader ranges of normalized area than the 3D systems sampled in normalized volume. These results indicate that $\delta$ should be regarded as a system-dependent parameter rather than a universal value. When broader configurational coverage is required, preliminary sampling can evaluate the resulting strain or normalized area/volume distribution, allowing this parameter to be adjusted to the target configurational range.

A related trend is observed in the elastic constants involving coupled strain directions. The deviations between NEP and PBE are generally more pronounced for off-diagonal elastic constants than for constants associated with deformation along a single principal direction. This may be partly related to the configurational representation used in the present implementation, in which lattice-vector perturbations change their lengths while preserving their orientations. Consequently, the generated datasets do not explicitly sample cell shear or changes in the angles between lattice vectors, which may limit the representation of coupled deformation modes relevant to off-diagonal elastic constants such as $C_{12}$. Accurately describing these quantities may therefore benefit from explicitly including shear and coupled strain configurations in the candidate ensemble. For graphite, an additional challenge arises from the weak interlayer vdW interactions, which strongly influence the out-of-plane elastic response and may contribute to the larger deviations observed for $C_{33}$ and $C_{44}$. These results highlight that dataset representativeness should be assessed not only by overall displacement and strain ranges but also by the specific deformation modes and interactions relevant to the target properties.

The transferability tests further indicate that the information captured from the planar carbon structure can remain useful for describing geometrically distinct configurations. The consistent results obtained for the CNTs indicate that the graphene NEP model can reproduce the expected vibrational properties of these non-planar carbon systems. This result is particularly relevant for compact dataset construction, since it shows that representative sampling of the reference structure can provide information applicable beyond the exact configuration used to generate the dataset.

Overall, these results support PI-kmeans as a simple pre-selection strategy for MLIP dataset construction. Its main advantage is that it reduces configurations before DFT calculations, allowing expensive first-principles labeling to focus on representative configurations rather than the entire generated ensemble. The approach does not eliminate the need to define the configurational space appropriately, as the perturbation amplitude, lattice variations, number of selected configurations, and targeted deformation modes remain important parameters. Nevertheless, stochastic phonon-like sampling combined with clustering provides a practical route to compact datasets without requiring AIMD trajectories or iterative active-learning cycles. The PIkmeans code can also be integrated into active-learning approaches by providing a compact, representative initial dataset for subsequent iterative refinement.
\section*{Methods}
\subsection*{PIkmeans Algorithm and Implementation}

The proposed phonon-inspired $k$-means workflow was implemented in the Python-based PIkmeans code using the ASE~\cite{HjorthLarsen2017the}, NumPy~\cite{Harris2020array}, and scikit-learn~\cite{Pedregosa2011scikit} libraries. The code takes a relaxed reference structure as input and generates a large ensemble of candidate configurations by applying stochastic phonon-like correlated displacements to the atomic positions, together with optional perturbations of the lattice vectors. The generated configurations are represented in a feature space defined by the atomic displacements relative to the reference structure and the changes in the selected lattice-vector lengths.

For each candidate configuration, we construct the atomic displacement field as a superposition of randomly generated harmonic waves. We randomly select the number of waves within a predefined range, and assign each wave a nonzero integer wave vector, a random polarization direction, and a random phase. The displacement field can therefore be written schematically as
\begin{equation}
\mathbf{u}_i =
\sum_{m=1}^{N_{\mathrm{modes}}}
A_m
\cos\left(2\pi\mathbf{k}_m\cdot\mathbf{s}_i+\phi_m\right)
\hat{\mathbf{e}}_m,
\end{equation}
where $\mathbf{u}_i$ is the displacement of atom $i$, $\mathbf{k}_m$ is the wave vector of mode $m$, $\mathbf{s}_i$ denotes the fractional coordinates of atom $i$, $\phi_m$ is a randomly sampled phase, $\hat{\mathbf{e}}_m$ is a randomly sampled unit polarization vector, and $A_m$ is the corresponding mode amplitude. The amplitudes are sampled according to an inverse wave-vector-magnitude dependence, $A_m\propto |\mathbf{k}_m|^{-1}$, with an additional random factor. Importantly, these perturbations are phonon-like stochastic harmonic distortions and are not obtained from the eigenvectors or frequencies of a DFT dynamical matrix.

The active-axis option restricts the resulting displacement field to user-defined Cartesian directions. Accordingly, the displacement space can be defined along one, two, or three Cartesian directions, corresponding to linear, circular, or spherical regions, respectively. The maximum displacement amplitude $(\delta)$ defines the radius of the corresponding displacement space, such that the largest atomic displacement in each configuration is limited by this parameter. For systems containing more than one atom, the mass-weighted center-of-mass displacement is removed to eliminate global translational motion. The displacement field is then rescaled to satisfy the prescribed value of $\delta$. An optional amplitude-sampling procedure can further scale this value between 15\% and 100\% of $\delta$.

The active-vector option controls lattice-vector perturbations independently. The vectors $v_x$, $v_y$, and $v_z$ correspond to the first, second, and third lattice vectors, respectively, and can be selected individually or in combination. Thus, $v_xv_yv_z$ varies all three lattice vectors, whereas $v_xv_y$ varies only the first two and $v_z$ varies only the third. The option \texttt{none} leaves the simulation cell unchanged, while \texttt{auto} infers the active vectors from the reference structure's periodicity and vacuum. The change in the length of each active lattice vector is obtained from the signed mean of the corresponding displacement component,
\begin{equation}
\Delta L_{\alpha} =
\frac{1}{N}\sum_{i=1}^{N}u_{i,\alpha},
\end{equation}
which prevents the magnitude of the cell perturbation from artificially increasing with the number of atoms in the reference supercell. Only the selected lattice vectors are modified; their directions are preserved, and the atomic positions are not rescaled during this operation.

The feature vector used for clustering consists of the selected lattice-vector changes followed by the atomic displacement components along the active Cartesian directions,
\begin{equation}
\mathbf{X} =
\left[
\Delta\mathbf{L},
\mathbf{u}_1,
\mathbf{u}_2,
\ldots,
\mathbf{u}_N
\right].
\end{equation}
The lattice-vector components are multiplied by a user-defined scaling factor before clustering to control their relative contribution to the configurational distance. Thus, the clustering simultaneously accounts for changes in the atomic configuration and simulation-cell geometry.

The configurational representation is defined relative to a fixed reference structure and atomic indexing rather than absolute Cartesian positions. We explicitly remove global translational motion, but we do not apply explicit rotational or permutation symmetrization. Consequently, the feature representation is not generally invariant to global rotations or permutations of equivalent atoms.

We then partition the candidate configurations into $K$ clusters using the MiniBatch-$k$-means algorithm implemented in scikit-learn. The clustering minimizes the within-cluster sum of squared Euclidean distances,
\begin{equation}
\underset{\{\mathcal{C}_k\}_{k=1}^{K}}{\mathrm{minimize}}
\sum_{k=1}^{K}
\sum_{\mathbf{X}_i\in\mathcal{C}_k}
\left\|
\mathbf{X}_i-\boldsymbol{\mu}_k
\right\|^2,
\end{equation}
where $\mathcal{C}_k$ denotes cluster $k$, $\mathbf{X}_i$ is the feature vector of candidate configuration $i$, and $\boldsymbol{\mu}_k$ is the corresponding cluster centroid, defined as
\begin{equation}
\boldsymbol{\mu}_k=
\frac{1}{|\mathcal{C}_k|}
\sum_{\mathbf{X}_i\in\mathcal{C}_k}
\mathbf{X}_i.
\end{equation}

We adopted MiniBatch-$k$-means to cluster large candidate ensembles without requiring the complete feature matrix to be processed simultaneously in memory. The algorithm is applied iteratively to batches of candidate configurations, updating the cluster centroids throughout the process. Because a cluster centroid does not necessarily correspond to a physically generated configuration, the representative of each cluster is selected as the original candidate configuration nearest to its centroid,
\begin{equation}
i_k^\ast=
\underset{i\in\mathcal{C}_k}{\operatorname{argmin}}
\left\|
\mathbf{X}_i-\boldsymbol{\mu}_k
\right\|.
\end{equation}
Consequently, the final dataset consists exclusively of configurations generated in the initial ensemble rather than mathematical centroid structures.

We reconstruct the selected configurations from their corresponding feature vectors and store them in the extended XYZ format, along with metadata describing the sampling and selection procedures. The fixed atomic indexing of the reference structure is preserved throughout the procedure, ensuring a consistent displacement-based representation of the generated configurations.

\subsection*{Configurational Dataset Generation}

We constructed the configurational datasets from fully relaxed DFT structures of graphene, $h$-BN, graphite, and diamond. For each material, \num{e5} candidate configurations were generated using the PIkmeans code, with a maximum displacement amplitude of $\delta=\qty{0.20}{\angstrom}$. We considered all three Cartesian directions ($x$, $y$, and $z$) as active axes and set all three lattice vectors as active vectors. We considered 200 clusters for each candidate ensemble, resulting in 200 selected configurations per material. We used the same parameters for all four systems to provide a consistent basis for evaluating the dataset-generation strategy. The selected materials cover different chemical and structural environments. Graphene represents a 2D single-element covalent material and serves as a simple benchmark. $h$-BN has a similar planar geometry but contains two atomic species, introducing chemical diversity. Graphite extends the assessment to a 3D layered structure characterized by strong intralayer covalent bonding and weak interlayer vdW interactions. Diamond represents a 3D covalent carbon structure with a distinct bonding topology from both graphene and graphite. In addition, we selected the $(10,10)$ armchair and $(17,0)$ zigzag CNTs as out-of-distribution tests for the graphene potential, since their curved geometries and distinct chiralities are not explicitly represented in the training dataset. These systems therefore directly assess whether the potential transfers from the planar graphene environment to non-planar carbon structures with different local geometries while retaining similar $sp^2$ hybridization. This set therefore allows the same dataset-generation protocol to be applied to materials with different dimensionalities, chemical compositions, bonding characteristics, and geometrical environments.

\subsection*{Density functional theory calculations}

We performed all first-principles calculations using the all-electron Fritz Haber Institute \textit{Ab-Initio} Molecular Simulations (FHI-AIMS) package~\cite{Blum2009ab}. We used the predefined ``tight'' basis set option for all elements to ensure higher accuracy. We used the Perdew--Burke--Ernzerhof (PBE) generalized-gradient approximation (GGA) for the exchange--correlation functional~\cite{Perdew1996generalized}. We sampled the Brillouin zone using a $\Gamma$-centered \textit{k}-point mesh with a reciprocal lattice spacing of \qty[per-mode=power]{0.2}{\per\angstrom}. For 2D systems, we included a vacuum layer of \qty{20}{\angstrom} along the out-of-plane direction to minimize interactions between periodic images. For graphite, we included the vdW dispersion correction via the Tkatchenko--Scheffler (TS) method~\cite{Tkatchenko2009accurate}. When needed, we fully relaxed atomic positions and lattice parameters using the Broyden--Fletcher--Goldfarb--Shanno (BFGS) algorithm~\cite{Nocedal2006numerical} until the forces on atoms were below \qty{e-3}{\electronvolt\per\angstrom}.

\subsection*{NEP models training}

We labeled the compact datasets obtained through the phonon-like \textit{k}-means selection using the DFT calculations described above and then used them to train neuroevolution potential (NEP) models. We used the reference energies, atomic forces, and virial tensors from the first-principles calculations as target quantities during model optimization. We trained NEP models using the NEP executable from the Graphics Processing Units Molecular Dynamics (GPUMD) package~\cite{Fan2022gpumd, Xu2025gpumd}. For each material, we divided the 200 selected configurations into training and test subsets of 160 and 40 configurations, respectively (80\% and 20\% of the dataset).
The NEP hyperparameters, including the cutoff radius, descriptor settings, and optimization parameters, were adopted directly from the official NEP documentation and kept unchanged across all models, so differences in performance could be attributed primarily to the quality and representativeness of the selected training configurations. The models were trained for at least \num{e4} generations, until the loss functions converged.

\subsection*{Molecular dynamics calculations}

We performed molecular dynamics simulations using the GPUMD package, employing the trained NEP models to describe interatomic interactions. When required, atomic positions and lattice parameters were fully relaxed using the FIRE algorithm~\cite{Gunol2020assessment} until the forces on atoms were below \qty{e-3}{\electronvolt\per\angstrom}. All finite-temperature simulations used a \qty{1}{\fs} time step. 

\subsection*{Structural, energetic, and elastic properties}

We determined equilibrium structural properties independently using both DFT and the trained NEP models. We obtained the lattice parameters after full structural optimization, relaxing both atomic positions and simulation-cell parameters until convergence. The cohesive energy was calculated according to $E_{\mathrm{coh}}=\left(E_{\mathrm{total}}-\sum_{i=1}^{N_{\mathrm{type}}}N_iE_i\right)/N_{\mathrm{total}}$, where $E_{\mathrm{total}}$ is the total energy of the structure, $N_{\mathrm{total}}$ is the total number of atoms, $N_{\mathrm{type}}$ is the number of atomic species, $N_i$ is the number of atoms of species $i$, and $E_i$ is the total energy of an isolated atom of species $i$.

The elastic constants were obtained from the linear stress-strain relationship. We applied small positive and negative strains ranging from $-1.0\%$ to $+1.0\%$ to the equilibrium structures and calculated the resulting stress components. We then extracted the elastic constants $(C_{ij})$ from the slopes of linear fits to the corresponding stress--strain curves. For the 3D systems, the stress is expressed in terms of the equilibrium cell volume, whereas for the 2D materials, the corresponding elastic response was formulated using the equilibrium area. The resulting elastic constants were then used to determine the 2D Young's modulus and Poisson's ratio of the hexagonal 2D systems according to $Y_{\mathrm{2D}}=(C_{11}^{2}-C_{12}^{2})/C_{11}$ and $\nu=C_{12}/C_{11}$, respectively.

\subsection*{Vibrational properties}

We calculated phonon dispersions using the finite-displacement method as implemented in the Phonopy package~\cite{Togo2015first}. For each system, we constructed a supercell from the relaxed unit cell and generated a set of symmetry-inequivalent atomic displacements. We evaluated the corresponding atomic forces using either DFT or the trained NEP model. The supercell dimensions were chosen based on the individual crystal structures and therefore varied across systems. We then used the force-constant matrices from these calculations to construct the dynamical matrix and calculate phonon frequencies along the selected high-symmetry paths in the Brillouin zone. We applied the acoustic sum rule to ensure correct vibrational behavior at the $\Gamma$ point.

We calculated the directional vibrational density of states (VDOS) from the Fourier transform of the velocity autocorrelation function (VACF) obtained from molecular dynamics simulations at \qty{300}{\kelvin}. Each system was equilibrated in the canonical (NVT) ensemble for \qty{100}{\ps} using a Nosé--Hoover thermostat~\cite{Nos1984, Hoover1985} with a \qty{0.1}{\ps} damping time, followed by a \qty{100}{\ps} production run in the microcanonical (NVE) ensemble. We recorded atomic velocities every \qty{5}{\fs}. The VDOS was calculated directly by GPUMD from the velocity autocorrelation function according to $\mathrm{VDOS}_{\alpha}(\nu) = \int_{0}^{\infty} \langle \sum_{j=1}^{N} v_{j,\alpha}(t)v_{j,\alpha}(0) \rangle e^{-2\pi i\nu t}\,dt,$ where $\alpha=x,y,z$ denotes the Cartesian direction, $v_{j,\alpha}$ is the $\alpha$-component of the velocity of the $j$-th atom, $\nu$ is the frequency, and $N$ is the number of atoms.

\section*{Declaration of generative AI and AI-assisted technologies}
During the preparation of this manuscript, the authors used OpenAI's ChatGPT (GPT-6) to assist with language revision, structural refinement, and consistency checks. The authors reviewed and edited all AI-assisted content and take full responsibility for the scientific accuracy, interpretation, and final content of the manuscript.

\section*{Data availability}
The datasets generated and/or analyzed during the current study are available from the corresponding author upon reasonable request.

\section*{Code availability}
The Python implementation of the PIkmeans code used in the current study is publicly available on GitHub at \url{https://github.com/jdelima96/pikmeans}.

\begin{suppinfo}

Additional parity plots for energy, atomic forces, and stresses of the NEP models trained for the investigated materials, complementing the training and validation results presented in the main text for graphene.

\end{suppinfo}

\section*{Author contributions}

R.M.T.: Conceptualization, Methodology, Software, Formal analysis, Investigation, Writing - review and editing. J.L.: Conceptualization, Methodology, Software, Formal analysis, Investigation, Data curation, Visualization, Writing - original draft, Writing - review and editing. C.M.O.B.: Validation. A.C.D.: Validation. L.M.: Validation. C.F.W.: Conceptualization, Methodology, Resources, Supervision, Funding acquisition. L.A.R.J.: Conceptualization, Methodology, Resources, Supervision, Project administration, Funding acquisition, Writing - review and editing. All authors reviewed and approved the final manuscript.

\section*{Acknowledgments}

We thank the Coaraci Supercomputer for computer time (FAPESP grant \#2019/17874-0) and the Center for Computing in Engineering and Sciences at UNICAMP (FAPESP grant \#2013/08293-7). We also acknowledge the National Laboratory for Scientific Computing (LNCC/MCTI, Brazil) for providing HPC resources on the SDumont supercomputer. J.L. and C.F.W. acknowledge support from the Coordination for the Improvement of Higher Education Personnel (CAPES). C.F.W. also acknowledges support from the Brazilian National Council for Scientific and Technological Development (CNPq) and the Araucaria Foundation. The funders had no role in study design, data collection and analysis, decision to publish, or preparation of the manuscript. R.M.T. acknowledges CNPq for financial support (grants 307371/2025-5 and 444069/2024-0). L.A.R.J. acknowledges funding from FAPDF-PRONEM (grant 00193.00001247/2021-20), PDPG-FAPDF-CAPES Centro-Oeste (grant 00193-00000867/2024-94), CNPq (grants 301577/2025-0 and 444111/2024-7), and the Research Council of Norway (project 104795100).

\bibliography{references}
\includepdf[pages=-]{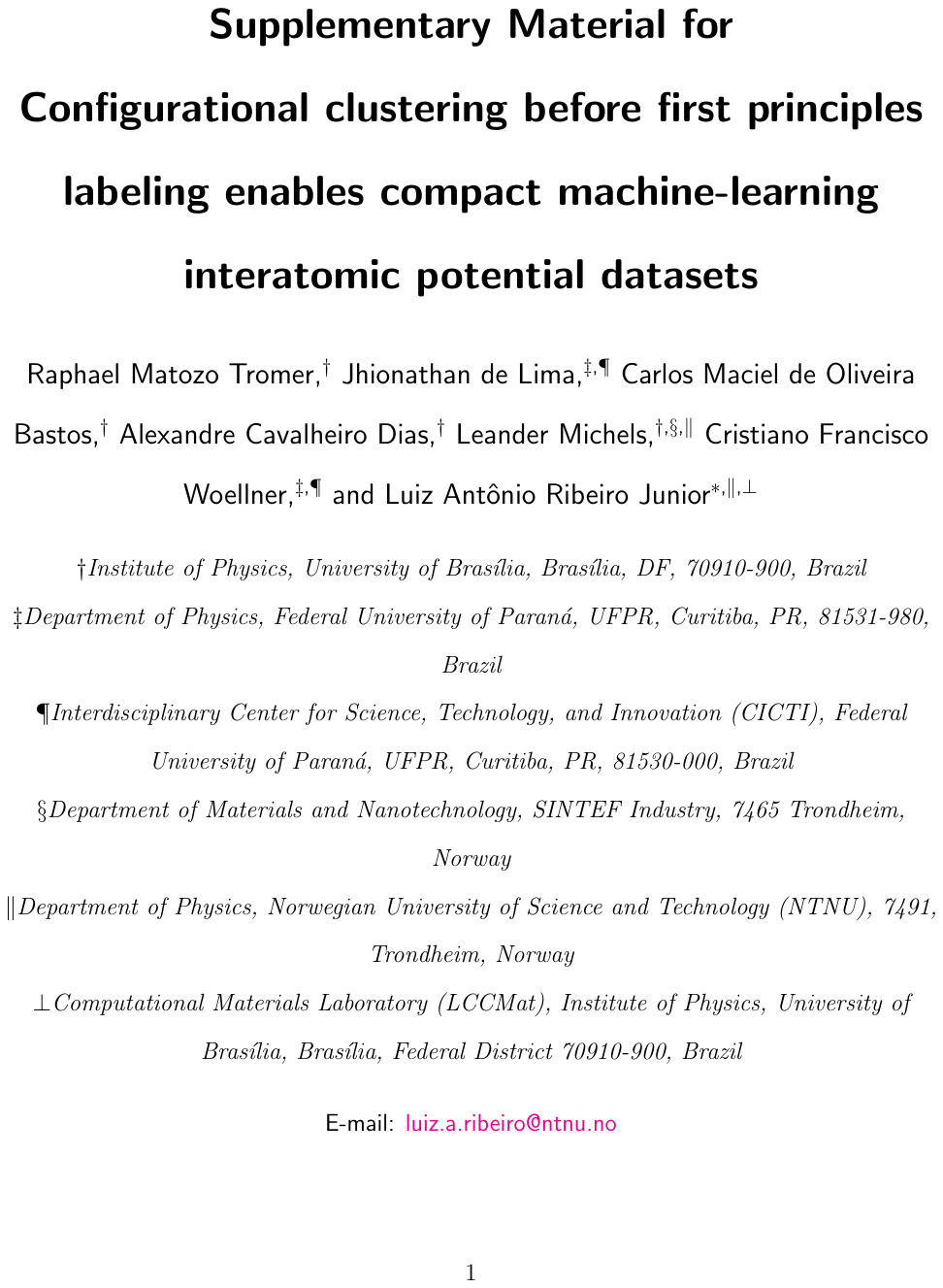}

\end{document}